\documentclass[11pt,reqno]{amsart}
\usepackage[T1]{fontenc}
\usepackage{amsmath,amssymb,amsthm,mathtools,mathpazo,mathrsfs,microtype}
\usepackage[letterpaper,margin=1.05in,headheight=14pt]{geometry}
\usepackage[normalem]{ulem}
\usepackage{xcolor}
\usepackage[colorlinks=true,linkcolor=blue!45!black,citecolor=blue!45!black,urlcolor=blue!45!black]{hyperref}
\allowdisplaybreaks[2]
\newtheorem{theorem}{Theorem}[section]
\newtheorem{proposition}[theorem]{Proposition}
\newtheorem{lemma}[theorem]{Lemma}
\newtheorem{conjecture}[theorem]{Conjecture}
\newtheorem{corollary}[theorem]{Corollary}
\theoremstyle{definition}
\newtheorem{definition}[theorem]{Definition}
\theoremstyle{remark}
\newtheorem{remark}[theorem]{Remark}
\numberwithin{equation}{section}
\newcommand{\C}{\mathbb C}
\newcommand{\R}{\mathbb R}
\newcommand{\CP}{\mathbb {CP}}
\newcommand{\cM}{\mathcal M}
\newcommand{\cA}{\mathcal A}
\newcommand{\cG}{\mathcal G}
\newcommand{\cV}{\mathcal V}
\newcommand{\cL}{\mathcal L}
\newcommand{\dbar}{\bar\partial}
\newcommand{\ii}{\mathrm i}
\newcommand{\Id}{\mathrm{Id}}
\newcommand{\dd}{\mathrm d}

\newcommand{\Tr}{\operatorname{Tr}}
\newcommand{\diag}{\operatorname{diag}}
\newcommand{\Rea}{\operatorname{Re}}
\newcommand{\Ima}{\operatorname{Im}}
\newcommand{\Lie}{\operatorname{Lie}}
\newcommand{\ip}[2]{\langle #1,#2\rangle}
\newcommand{\ipr}[2]{\langle #1,#2\rangle_R}
\newcommand{\norm}[1]{\lVert #1\rVert}

\newcommand{\murel}{\mu_{\mathrm{rel}}}
\newcommand{\muFN}{\mu_{\mathrm{FN}}}

\newcommand{\off}{\mathrm{off}}
\newcommand{\dg}{\mathrm{diag}}

\title[A moment map for twisted wild moduli spaces]{A moment map for the twisted wild moduli spaces $\cM_{K,N}$}
\author{Laura Fredrickson}
\author{Chih-Chung Liu}
\author{Hsiao-Tzu Tsai}

\begin{document}
\begin{abstract}
We compute a moment map for the $U(1)$-action on the smooth locus of
Fredrickson--Neitzke's twisted wild moduli spaces $\cM_{K,N}$, for
relatively prime positive integers $K,N$ with $K\geq2$.
Boalch explains that Biquard--Boalch's analytic framework extends
to the ramified setting. We assume the identification of the
resulting analytic moduli space with $\cM_{K,N}$, together with
the analytic deformation description and its $L^2$ K\"ahler form.
For a filtered Higgs bundle $(\mathcal E,\varphi)\in\cM_{K,N}$, let $h$ be its harmonic metric.
We prove that the regularized Higgs-field norm
\[
 \muFN(\mathcal E,\varphi,h)=\lim_{R\to\infty}\frac{\ii}{\pi}
 \int_{|z|<R}\Tr\!\left(\varphi\wedge\varphi^{*_h}
       -\Id\,|z|^{2N/K}\dd z\wedge\dd\bar z\right)
\]
is a moment map for the $U(1)$-action with respect to the real
symplectic form $\omega_I$ on the smooth locus of $\cM_{K,N}$. This proves
Fredrickson--Neitzke's moment-map conjecture under the stated
analytic assumptions.
\end{abstract}

\maketitle

\setcounter{tocdepth}{1}

\tableofcontents

\section{Introduction}\label{sec:introduction}

In this paper, we describe the $U(1)$ moment map on certain twisted wild Hitchin moduli spaces $\mathcal{M}_{K,N}$, labeled by two coprime natural numbers $K$ and $N$ such that $K \geq 2$. The associated Higgs bundle moduli space consists of filtered $SL(K)$-Higgs bundles on the marked curve $(\mathbb{CP}^1,\{\infty\})$ with a ramified irregular singularity at $\infty$ specified by the spectral model

\[ \lambda^K = z^N (\mathrm{d}z)^K,\]

\noindent where $z$ is the affine coordinate on $\mathbb{C}=\mathbb{CP}^1-\{\infty\}$ and $\lambda$ denotes the spectral cotangent variable.
The moduli spaces $\mathcal{M}_{K,N}$ are expected to have a complete hyperk\"ahler metric and to enjoy many of the usual properties of Hitchin moduli spaces. Together, these spaces form one of the simplest families of Hitchin moduli spaces.\footnote{One indication of the simplicity of $\cM_{K,N}$ is that the
vertex algebra of the corresponding $(A_{K-1},A_{N-1})$ Argyres--Douglas
theory is conjecturally the $(K,K+N)$ minimal model of $\mathcal W_K$
\cite{CS16}. These algebras generalize the Virasoro minimal models and
have only finitely many irreducible modules, one for each circle-fixed
point of $\cM_{K,N}$ \cite{FN21}. For the role of circle-fixed points in wild Hitchin characters, see \cite{FPYY18}.}

\bigskip

One of the celebrated features of Hitchin systems on an unpunctured compact Riemann surface $C$ is the existence of a Hamiltonian $U(1)$-action with respect to the symplectic form $\omega_I$, where $I$ is the Higgs complex structure. An ordinary Higgs bundle consists of a smooth complex vector bundle $E\to C$
with a holomorphic structure $\dbar_E$   and a field
$\varphi\in\Omega^{1,0}(C,\operatorname{End}E)$ satisfying $\dbar_E\varphi=0$.
The $\C^\times$-action sends $[(\dbar_E,\varphi)]$ to $[(\dbar_E,t\varphi)]$  (cf. \cite{Hit87a}).
In the parabolic and wild settings, $\varphi$ has prescribed poles along a divisor $D \subset C$.  The {$\C^\times$}-action acts on the fixed data at the punctures {$D \subset C$}; consequently, the Hitchin moduli space only admits a {$\C^\times$}-action when that data is fixed by the {$\C^\times$}-action. It is perhaps surprising then that $\mathcal{M}_{K,N}$ admits a $\C^\times$-action---albeit a modified one! Fredrickson and Neitzke define a modified $\C^\times$-action that incorporates a rescaling of the base Riemann surface $C=\CP^1$~\cite{FN21}. With $c=K/(K+N)$, put
\begin{equation} \rho_t(z) = \mathrm{e}^{-c t}z. \end{equation}
We write $\mathcal E$ for the filtered holomorphic bundle. The modified $\C^\times$-action is given by
\begin{equation}\label{eq:algebraic-action}
 [(\mathcal{E}, \varphi)] \mapsto (\rho_t^* \mathcal{E}, e^{t} \rho_t^* \varphi),  \qquad t \in \C/2\pi\ii(K+N)\mathbb Z.
\end{equation}

By nonabelian Hodge theory, a stable Higgs bundle determines a solution of Hitchin's equations up to unitary gauge. Its harmonic metric  $h$ satisfies \emph{Hitchin's equations}
\begin{equation}
 F^{\perp}_{\nabla(\dbar_E, h)}+[\varphi,\varphi^{*_h}]=0,\qquad \dbar_E\varphi=0,
 \label{Hitchin Equations intro}
\end{equation}
where $\nabla(\dbar_E, h)$ is the Chern connection determined by $\dbar_E$ and $h$. Here, $F_{\nabla(\dbar_E, h)}^\perp$ is the trace-free part of the curvature of $\nabla(\dbar_E, h)$ and $\nabla(\dbar_E,h)^{0,1}=\dbar_E$ is the given holomorphic structure. Brackets of endomorphism-valued forms denote graded commutators. The subgroup $t = i \tau$, with $\tau \in \R/2\pi(K+N)\mathbb Z$, gives a $U(1)$-action on the space of solutions\footnote{The generator $X$ and moment map $\muFN$ in Theorem~\ref{cor:moduli-moment-map} correspond to this parameter $\tau$. For the $2\pi$-periodic parameter $\tau/(K+N)$, they are $(K+N)X$ and $(K+N)\muFN$, respectively.}. We use the Higgs-bundle and gauge-theoretic descriptions of this circle action interchangeably.

In the case of ordinary Hitchin moduli spaces and strongly parabolic Hitchin moduli spaces \footnote{By ``strongly parabolic'', we mean that at every point of $D$ the residue of the Higgs field strictly lowers the parabolic filtration, and hence is nilpotent.}, the moment map of the $U(1)$-action with respect to the symplectic form $\omega_I$ is a scalar multiple of the squared $L^2$-norm of the Higgs field  $\ii \int_C \mathrm{Tr} \left(\varphi \wedge \varphi^{*_h} \right)$\cite{Hit87a,GGM07}; the $L^2$-norm is taken using the harmonic metric $h$ on $E$. The fixed components of the circle action are the critical manifolds of its moment map. Hitchin used their Morse indices to compute Betti numbers in rank two with fixed determinant of odd degree \cite[Section~7]{Hit87a}, and Gothen made the corresponding calculation in rank three \cite{Got94}.

For a wild Higgs bundle $(\mathcal{E}, \varphi)$ in $\cM_{K,N}$, the ordinary $L^2$-norm of $\varphi$ diverges because of the prescribed growth of its eigenvalues at infinity.
After subtracting the leading term, one might hope that
\begin{equation}\label{eq:FN-intro}
 \muFN(\mathcal E, \varphi, h)=\lim_{R\to\infty}\frac{\ii}{\pi}
 \int_{D_R}\Tr\!\left(\varphi\wedge\varphi^{*_h}
       -\Id\,|z|^{2N/K}\dd z\wedge\dd\bar z\right),
 \qquad D_R=\{|z|<R\},
\end{equation}
would serve as a $U(1)$-moment map on $\cM_{K,N}$ with respect to $\omega_I$. The subscript `FN' stands for Fredrickson--Neitzke, who formulated the following conjecture:
\begin{conjecture}[Fredrickson--Neitzke] The regularized $L^2$-norm
$\muFN$ is a moment map for the $U(1)$-action \eqref{eq:algebraic-action} on $\cM_{K,N}$, with respect to the symplectic form $\omega_I$.
\end{conjecture}
The integral in \eqref{eq:FN-intro} is typically only conditionally convergent, so we take the limit over disks centered at the origin.\footnote{For example, in $\cM_{2,3}$ consider $\varphi=\Phi\,\dd z$ with
$-\det\Phi=z^3+a$, $a\ne0$. Let $z=|z|e^{\ii\vartheta}$. Applying the arithmetic--geometric
inequality implies
\[
 \Tr(\Phi\Phi^{*_h})-2|z|^3
 \geq 2\bigl(|z^3+a|-|z|^3\bigr)
 \geq 2\Rea(ae^{-3\ii\vartheta}).
\]
The last expression exceeds $|a|$ on a sector of infinite area, ruling out absolute convergence.}

We prove this conjecture in this article. Note that Fredrickson--Neitzke constructed $\cM_{K,N}$ as a set in \cite{FN21}. To prove this conjecture, we need to know something about the hyperk\"ahler structure on $\mathcal{M}_{K,N}$. In particular, we need its real symplectic form $\omega_I$.

One difficulty, therefore, is that neither $\omega_I$ nor the full hyperk\"ahler structure on $\mathcal{M}_{K,N}$ has been defined in the literature; in fact, the smooth manifold structure of  $\mathcal{M}_{K,N}$ is not verified. Hitchin's construction on a compact unpunctured curve \cite[Theorem~6.7]{Hit87a} and Biquard--Boalch's construction for \emph{unramified} irregular singularities \cite[Theorem~5.4]{BB04} give the smooth moduli space its hyperk\"ahler structure as an infinite-dimensional hyperk\"ahler quotient of a configuration space $\mathcal{A}$ by the unitary gauge group $\mathcal{G}$. In the presence of singularities, the configuration space $\mathcal{A}$ and the unitary gauge group $\mathcal{G}$ are defined using weighted Sobolev or H\"older spaces. The hyperk\"ahler structure on $\mathcal{A}$ is trivial. The Riemannian metric is just the usual $L^2$-metric, $I$ is multiplication by $\ii$, and the definition of $\omega_I$ follows. Smoothness of the Hitchin moduli space comes from ellipticity of a certain complex.

We do not give a construction of the full hyperk\"ahler structure on $\mathcal{M}_{K,N}$. However, even though the irregular singularities are \emph{ramified}, there is an obvious conjectural construction of $\mathcal{M}_{K,N}$. We essentially state that $\mu_{\mathrm{FN}}$ is the moment map of the $U(1)$-action with respect to the real symplectic form $\omega_I$ in this conjectural construction. We briefly explain:
Biquard--Boalch constructed complete hyperk\"ahler moduli spaces for prescribed
diagonal irregular parts \cite{BB04}.
For a ramified irregular
type, the corresponding strategy is to pass to a finite cover
near the puncture, diagonalize the irregular part there, and
impose equivariance under the deck transformations so that the
fields descend. Boalch stated that their methods extend to this
ramified setting \cite[Remark~4]{Boa12}.
Eper and Szab\'o use this equivariant construction for certain twisted rank-three Painlev\'e moduli spaces \cite[Theorem~2.1]{ES25}.
In shortly-forthcoming work,
Yongmin Park, a PhD student of the first author, follows this strategy and identifies the resulting analytic
moduli space with the Higgs bundle moduli space $\cM_{K,N}$ appearing in Fredrickson--Neitzke.

\begin{theorem}[Main Theorem]\label{cor:moduli-moment-map}
Assume that the Higgs bundle moduli space $\cM_{K,N}$ can be identified with the conjectured analytically constructed moduli space by an identification that respects the smooth structure, circle action
and $L^2$ K\"ahler form. Assume also that the induced circle action is smooth and that there are
local families of solution representatives as in Remark~\ref{rem:park}.

Then, the regularized function $\muFN$ is a smooth moment map for
the $U(1)$-action on the smooth locus of $\cM_{K,N}$, with respect to the symplectic form $\omega_I$. Equivalently,
\begin{equation}\label{eq:reduced}
 \dd\muFN=-\iota_X\omega_I,
\end{equation}
where $X$ is the infinitesimal generator of the circle action
on the smooth moduli space with respect to $\tau$
and $\iota_X$ denotes contraction with $X$ in the first slot.
\end{theorem}

The calculation itself takes place on an infinite-dimensional
configuration space $\cA$ of pairs consisting of a unitary
connection and a Higgs field. This space carries a $U(1)$-action,
a symplectic form $\omega_I$, and an action of the unitary gauge
group $\cG$, the group of bundle transformations preserving the
fixed metric and the prescribed behavior at infinity.

One crucial insight in this article is that the $U(1)$-action from Fredrickson--Neitzke \eqref{eq:algebraic-action} does not preserve the analytic configuration space $\mathcal{A}$. The space $\mathcal{A}$ is an affine space of weighted Sobolev perturbations of the cutoff pair $(\nabla_0,\varphi_0)$.  We present the necessary modification in \eqref{alt:action}. We emphasize, however, that the $U(1)$-action on $\mathcal{M}_{K,N}$ is unchanged.

We first construct an absolutely convergent quadratic functional $\murel$ whose derivative in a direction $V$ is $-\omega_I(X,V)$. On the configuration space this pairing makes sense even when the velocity $X$ of the circle orbit exists only in $L^2$ (Proposition~\ref{prop:circle-hamiltonian}).
We then show that, on solutions, the regularized norm $\muFN$ differs from $\murel$ by the explicit constant $c\norm{\alpha}^2$.

\subsection*{Organization}
Section~\ref{sec:background} reviews the relevant results of Fredrickson--Neitzke and Biquard--Boalch.

Section~\ref{sec:configuration} introduces the fixed reference and
weighted configuration space in the Biquard--Boalch approach,
together with the gauge group and deformation theory.

Section~\ref{alt:section} constructs the corrected circle action
and its relative moment map $\murel$.

Section~\ref{sec:proof of main theorem}
compares $\murel$ with the regularized Higgs norm $\muFN$ and proves
Theorem~\ref{cor:moduli-moment-map} on the smooth quotient.

\subsection*{Acknowledgements}
We thank Andrew Neitzke, Steven Rayan, and Yongmin Park for useful discussions.
The first author was partially supported by NSF DMS-2005258. The second and third authors were partially supported by Taiwan NSTC 114-2115-M-006-001. The first author used ChatGPT (Astra 6 and 6.2) to assist in generalizing a mathematical argument initially developed in a special case.

\section{Background}\label{sec:background}
Section~\ref{sec:filtered-higgs-base} recalls Fredrickson--Neitzke's definition of $\mathcal M_{K,N}$ as a set of isomorphism classes of good filtered Higgs bundles and describes its Hitchin base \cite{FN21}.
Section~\ref{sec:filtered-splitting} describes the stratification by filtered splitting type and the cyclic order induced by the Higgs field.
Section~\ref{sec:circle-fixed-strata} gives the unique circle-fixed point in each stratum and its harmonic metric.
Section~\ref{sec:bb-sobolev} reviews the fixed singular data and weighted Sobolev spaces in Biquard--Boalch's construction for unramified irregular singularities \cite{BB04}, which we use on the ramified cover in Section~\ref{sec:configuration}.

\subsection{Good filtered Higgs bundles and the Hitchin base}\label{sec:filtered-higgs-base}
Fredrickson--Neitzke define $\cM_{K,N}$ as the set of isomorphism
classes of good filtered $SL(K)$-Higgs bundles $(\mathcal E,\varphi)$
on $(\CP^1,\{\infty\})$ with the singularity described below
\cite[Definitions~2.12--2.13]{FN21}, in the terminology of Mochizuki
\cite{Moc21}. The lattices $\mathcal P_\beta\mathcal E$ increase with
$\beta$ and satisfy $w\mathcal P_\beta\mathcal E=\mathcal P_{\beta-1}\mathcal E$
near $w=1/z=0$.\footnote{We use the increasing pole-order filtration of
Fredrickson--Neitzke \cite[Definitions~2.1--2.2]{FN21} and
Mochizuki \cite[\S2.1.1]{Moc13}. Simpson's decreasing filtration
is given by $E_{a,\infty}=\mathcal P_{-a}\mathcal E$, so that
$E_{a+1,\infty}=wE_{a,\infty}$ \cite[p.~717]{Sim90}.} The jumps occur at integer translates of the following $K$ weights, spaced $1/K$ apart in the centered interval $(-\tfrac12,\tfrac12)$: \begin{equation}
 -\frac{K-1}{2K},\quad -\frac{K-3}{2K},\quad \ldots,\quad
 \frac{K-1}{2K}.
 \label{canonical weight}
\end{equation}
Each jump has multiplicity one. Equivalently,
one may use the parabolic bundle $\mathcal P_{1/2}\mathcal E$ with the
resulting full weighted flag in its fiber at infinity.  We say a harmonic metric $h$ is ``adapted to the filtration'' if the filtration $\mathcal P_\beta\mathcal E$ coincides with the filtration by growth order, i.e. $\mathcal{P}_\beta \mathcal{E}$ consists of local holomorphic sections on the
punctured disk satisfying $|s|_h=O(|w|^{-\beta-\varepsilon})$ for every
$\varepsilon>0$. As in  \cite{FN21}, we write $\nu_\infty(s)$ for the
least such $\beta$ for a nonzero meromorphic germ $s$.
The filtered determinant of $\mathcal{E}$ is trivialized\footnote{For a filtered line bundle $\mathcal L$ on $(\CP^1,\{\infty\})$,
choose a nonzero meromorphic section $s$. Its parabolic degree is
\[
 \operatorname{pdeg}\mathcal L=-\sum_{p\in\CP^1}\nu_p(s).
\]
At a finite point, $\nu_p(s)$ is the ordinary pole order, counted negatively
at a zero. At infinity we use the order defined by the filtration.
The sum is independent of $s$ since the divisor of a meromorphic function
has degree zero. The parabolic degree of a filtered bundle is
$\operatorname{pdeg}\mathcal E=\operatorname{pdeg}(\det\mathcal E)$.
For a filtered $SL(K)$-bundle the determinant trivialization gives
$\operatorname{pdeg}\mathcal E=0$ \cite[Definition~2.6]{FN21}.}.

The Higgs field
$\varphi$ is a trace-free endomorphism-valued one-form,
holomorphic on $\C$ and meromorphic at infinity.
The prescribed singularity has a simple description on the cover
$s\colon u\mapsto w=u^{2K}$.
An adapted frame section $e$ of filtration order $\beta$ pulls back to one of order $2K\beta\in\mathbb Z$, so $u^{2K\beta}s^*e$ has order zero and the filtration in this rescaled frame measures just the pole orders of the coefficients.
In a frame identifying the pulled-back
filtration with ordinary pole order in each component, write $\widetilde\varphi$ for the lifted Higgs field $s^*\varphi$. Then
\begin{equation}
 \widetilde\varphi=\varphi_{\mathrm{model}}+\varphi_{\mathrm{reg}},
 \qquad
 \varphi_{\mathrm{model}}=
\Lambda
 s^* \left(z^{N/K}\,\dd z\right),
\end{equation}
where the remainder $\varphi_{\mathrm{reg}}$ is an endomorphism-valued one-form holomorphic at $u=0$ and
\[\Lambda = \diag \left(e^{\frac{2j\pi i}{K}}\right)\]
is
the diagonal matrix of $K^{\textit{th}}$ roots of unity.

Coprimality makes the leading eigenvalues a single orbit around
infinity, so there is no proper Higgs subbundle and stability is automatic \cite[Remark~2.15]{FN21}.

The Hitchin map sends $(\mathcal{E},\varphi)$ to its characteristic polynomial,
as in \cite{Hit87b}.
\begin{proposition}[Hitchin base, Proposition 2.14 of \cite{FN21}.]
The  Hitchin base $\mathcal B_{K,N}$ is the affine space
of polynomials
\begin{equation}
 \lambda^K-z^N(\dd z)^K+
 \sum_{j=2}^K P_j(z)(\dd z)^j\lambda^{K-j},
 \qquad \deg P_j<\frac{N(j-1)}{K}-1 ,
\end{equation}
where $\lambda$ is the cotangent variable. The base has dimension
$\tfrac12(K-1)(N-1)$.
\end{proposition}

\subsection{The splitting type and its cyclic order}\label{sec:filtered-splitting}
The Birkhoff--Grothendieck theorem classifies holomorphic bundles on
$\CP^1$ by their unordered lists of line-bundle degrees.
On $(\CP^1, \{\infty\})$, there is an analogous splitting
for filtered bundles.
Write $\mathcal O(\alpha)$ for the filtered
line bundle on $(\CP^1, \{\infty\})$ such that
$\operatorname{pdeg}\mathcal O(\alpha)=\alpha$.
Every filtered $SL(K)$-bundle on the marked sphere splits as
$\mathcal{E}\simeq\bigoplus_{j=1}^K\mathcal O(\alpha_j)$, with
$\sum_j\alpha_j=0$ \cite[Lemma~2.8]{FN21}.

Write $\Phi=\varphi/\dd z$. For every nonzero meromorphic germ $v$
of $\mathcal E$ at infinity,
$$\nu_\infty(\Phi v)=\nu_\infty(v)+N/K.$$
Thus, the action of the Higgs field
singles out a cyclic
order on this list of degrees $\{\alpha_j\}_{j=1}^K$\cite[Lemma~2.16]{FN21}.

\begin{proposition}[Cyclic order of the splitting degrees, Proposition 2.19 of \cite{FN21}]\label{decomposition from cyclic partition}
For $(\mathcal{E},\varphi)\in\cM_{K,N}$ the degrees admit a unique cyclic
ordering for which, with indices read modulo $K$,
\begin{equation}\label{eq:weights}
 b_j:=\alpha_j-\alpha_{j+1}+N/K\in\mathbb Z_{\geq0},
 \qquad \sum_{j=1}^K b_j=N .
\end{equation}
In any splitting frame ordered this way, $b_j$ is the degree of the
$(j,j+1)$ entry of $\Phi=\varphi/\dd z$.
\end{proposition}
An ordered tuple $\mathbf b=(b_1,\ldots,b_K)$ of nonnegative integers
summing to $N$ defines a \emph{cyclic $K$-partition} $[\mathbf b]$
by identifying cyclic shifts. Conversely, the successive differences
above and $\sum_j\alpha_j=0$ recover the degrees from $[\mathbf b]$.

Consequently, $\cM_{K,N}$ admits a decomposition by filtered splitting type:
\begin{equation}
  \cM_{K,N}=\bigsqcup_{[\mathbf b]}\cM_{K,N}^{[\mathbf b]} .
\end{equation}

\subsection{The circle-fixed point in each stratum}\label{sec:circle-fixed-strata}
Fredrickson--Neitzke describe the $\C^\times$-fixed locus in \cite{FN21}. Each stratum contains exactly one class fixed by the circle action
in~\eqref{eq:algebraic-action}. In the splitting frame, a representative is
\begin{equation}
 \mathcal{E}_{\mathbf b}=\bigoplus_j\mathcal O(\alpha_j),\qquad
 \varphi_{\mathbf b}e_{j+1}=z^{b_j}e_j\,\dd z,\qquad e_{K+1}=e_1 .
\end{equation}
Here, $e_j$ is the canonical section for $\mathcal{O}(\alpha_j)$ that is identically 1 on $\mathbb{C}$ and has pole order $-\alpha_j$ at $\infty$. The characteristic polynomial of $\varphi_{\mathbf b}$ is $\lambda^K-z^N(\dd z)^K$, so all of
these fixed points lie in the fiber (the analogue of the nilpotent cone) over the same point of the Hitchin base.

The corresponding determinant-normalized harmonic metric for $(\mathcal{E}_\mathbf{b},\varphi_\mathbf{b})$ is
diagonal and radial. Precisely, it is the diagonal metric
\begin{equation}\label{eq:harmonic-reference-metric}
 h_{\mathbf b}=\diag\bigl(|z|^{-2\alpha_j}e^{v_j(|z|)}\bigr).
\end{equation}
The curvature equation in Hitchin's equations
gives the following system of ODEs for the radial functions $v_j$
\begin{equation}
  \frac14\left(v_j''(|z|)+\frac{1}{|z|}v_j'(|z|)\right)
  =|z|^{2N/K}\left(e^{v_j-v_{j+1}}-e^{v_{j-1}-v_j}\right).
  \label{the Toda type PDE for harmonic metric}
\end{equation}
This system is known as the \emph{cyclic affine Toda lattice with opposite signs}. For $K=2$, it reduces to an equation of Painlev\'e~III type studied in \cite{MSWW16,MSWW19}.
The harmonic metric $h_{\mathbf b}$ extends smoothly across $z=0$. Since its diagonal entries are positive there, \eqref{eq:harmonic-reference-metric} shows that $v_j(|z|)-2\alpha_j\log|z|$ has a finite limit as $z\to0$.
At infinity the functions $v_j$ decay exponentially in a positive power of $|z|$
\cite[Proposition~3.10 and Lemma~3.13]{FN21}.

In Proposition 4.1 of \cite{FN21}, the authors explicitly computed the value of $\muFN$ at fixed points:
\begin{equation}\label{eq:fixedvalue}
 \muFN(\mathcal E_{\mathbf b},\varphi_{\mathbf b},h_{\mathbf b})=c\norm{\alpha}^2,
 \qquad \norm{\alpha}^2=\sum_j\alpha_j^2.
\end{equation}
\subsection{Biquard--Boalch's Wild Hitchin Moduli Spaces}\label{sec:bb-sobolev}

To explain the $L^2$ K\"ahler form $\omega_I$ in our moment-map identity,
we recall how Biquard--Boalch obtain this form on the unramified moduli
space from deformations that preserve the singular data.

Fix a Hermitian bundle $(E,h_0)$  of rank $K$ on a compact marked curve $(C,D)$.
On the de Rham side, Biquard--Boalch consider meromorphic connections
with prescribed polar part and compatible parabolic weights at each marked
point. In a coordinate $w=r e^{\ii\theta}$ centered at the point, they
assume there is a holomorphic frame in which the connection has the form
\begin{equation}
 \dd+\left(\sum_{j=1}^n\frac{A_j}{w^j}+B(w)\right)\dd w,
\end{equation}
where all $A_j$ are diagonal and $B$ is holomorphic at $0$. Fix a model metric
\begin{equation}h_0=\diag(r^{2 \beta_j}),\end{equation}
where the diagonal matrix $\beta$ encodes the parabolic weights $(\beta_1,\ldots,\beta_K)$.
First rescale the holomorphic frame to make it orthonormal for $h_0$.
A further diagonal unitary change of frame on the punctured disk removes
the poles of order greater than one from the full unitary connection
$\nabla_0$. It commutes with the diagonal Higgs field and hence
preserves its polar terms.
 In this model frame $h_0=\Id$ and the reference
pair takes the form given in \cite[(1.6)--(1.7)]{BB04}
\begin{equation}
 \nabla_0=\dd+\ii\Rea(A_1)\,\dd\theta,\qquad
 \varphi_0=\frac12\sum_{j=2}^{n}A_j\frac{\dd w}{w^j}
             +\frac{A_1-\beta}{2}\frac{\dd w}{w}.
\end{equation}
Choose a global reference pair agreeing with these local models and set

\begin{equation}
D_0=\nabla_0+\varphi_0+\varphi_0^{*_{h_0}}.
\label{D 0 definition}
\end{equation}

On each punctured coordinate disk let $\mathrm{dvol}=r\,\dd r\,\dd\theta$
be Euclidean area. For a real weight $\gamma$, set
\begin{equation}\label{weighted L 2 functions}
 L^2_\gamma:=\{f:r^{-\gamma-1}f\in L^2(\mathrm{dvol})\},\qquad
 \norm{f}_{L^2_\gamma}^2:=\int |f|^2 r^{-2\gamma-2}\,\mathrm{dvol} .
\end{equation}
Biquard and Boalch decompose each endomorphism-valued one-form $a$ as $a=\sum_{i=0}^n a_i$.
In the common diagonal frame, write $a=\sum_{p,q}a_{pq}E_{pq}$, where $E_{pq}$ is the $(p,q)$ matrix unit. For $i \geq 1$, $a_i$ is the sum of the terms $a_{pq}E_{pq}$ for which $i$ is the largest integer in $\{1,\ldots,n\}$ with $[A_i,E_{pq}]\neq 0$. The summand $a_0$ consists of terms $a_{pq}E_{pq}$ that commute with every $A_i$.
When $A_n$
has distinct eigenvalues, $a_0$ is the diagonal part of $a$ and $a_n$
is its off-diagonal part.

For each integer
$k\geq0$, the local Sobolev condition of \cite[(2.4)]{BB04} is
\begin{equation}\label{weighted Sobolev space}
 a\in L^{k,2}_\gamma
 \quad\Longleftrightarrow\quad
 r^{-i(k-j)}\nabla_0^{\,j}a_i\in L^2_\gamma
 \quad (0\leq j\leq k,\;0\leq i\leq n).
\end{equation}
In particular, $a\in L^{1,2}_{-2+\delta}$ precisely when both
$r^{-i}a_i$ and $\nabla_0 a_i$ belong to $L^2_{-2+\delta}$ for every $i$.

For sufficiently small $\delta>0$, the admissible connections form the affine space
\begin{equation}
 \mathcal A:=D_0+L^{1,2}_{-2+\delta}(\Omega^1\otimes\operatorname{End}E).
\label{definition of configuration space}
\end{equation}

Biquard--Boalch choose the Sobolev weight $\delta>0$ below the
first positive critical weight of the model Laplacian at each puncture
\cite[Lemma~4.4 and Remark~4.5]{BB04}.
The admissible gauge group $\mathcal{G}$ consists of the unitary
gauge transformations $g$ for which (cf. \cite[(2.6)]{BB04})
\begin{equation}
(D_0g)g^{-1}\in L^{1,2}_{-2+\delta}(\Omega^1\otimes\operatorname{End}E).
\label{admissible condition}
\end{equation}

\begin{theorem}[Theorem 5.4 of \cite{BB04}]
The irreducible solutions of Hitchin's equations with these prescribed
data, modulo admissible unitary gauge transformations, form a smooth
hyperk\"ahler manifold. Its tangent spaces are represented by $L^2$-harmonic
endomorphism-valued one-forms, and its metric is their $L^2$ pairing.
If the moduli space for the prescribed data contains no reducible solutions,
this metric is complete.
\end{theorem}

The complex structure $I$ acts by multiplication by $\ii$ on
variations of both $\dbar_A=\nabla_A^{0,1}$ and $\varphi$. The associated K\"ahler
form is

\begin{equation}
\omega_I(V,W)=g_{L^2}(IV,W),
\label{associated Kahler form}
\end{equation}

\noindent where the metric is evaluated
on harmonic representatives.\footnote{At a solution with flat connection $D=\nabla_A+\varphi+\varphi^{*_{h_0}}$,
the harmonic representative of a tangent vector is an $L^2$ endomorphism-valued
one-form $v$ satisfying $Dv=0$ and $D^*v=0$ \cite[Theorem~5.4]{BB04}.
In a smooth gauge, interior elliptic regularity gives smoothness of $v$
on the punctured curve.} This is the form that enters our
moment-map identity, with the normalization in \eqref{eq:tangent-metric-form}.

\bigskip

For $\cM_{K,N}$ the parabolic weights at infinity are part of the fixed
singular data.
On the cover $w=u^{2K}$ these weights
become integers, so a change of frame by powers of $u$ identifies the pulled-back
filtration with ordinary pole order. In a unitary frame diagonalizing the
irregular term, the local model is
\begin{equation}\label{eq:prescribedmodel}
  \widetilde h_0=\Id,\qquad \widetilde\nabla_0=\dd,\qquad
  \widetilde\varphi_0=-2K\Lambda\,\frac{\dd u}{u^{2(N+K)+1}},
\end{equation}
where the diagonal entries of $\Lambda$ are the $K$th roots of unity.
In Section~\ref{sec:configuration} we construct a global cutoff pair
that agrees with this model near $u=0$ and impose deck equivariance on
its weighted perturbations.

\section{The deformation theory}\label{sec:configuration}

We use a cutoff metric at a $U(1)$-fixed point to choose a reference
connection whose lift agrees exactly with the prescribed model near infinity in \eqref{eq:prescribedmodel}.
The fixed point itself gives a harmonic solution in the same affine space.
We describe the admissible perturbations and gauge transformations on the
ramified cover and use deck equivariance to descend them to $\C$.

\subsection{The cutoff reference and the harmonic fixed point}

Fix a circle-fixed Higgs bundle $(\mathcal E_{\mathbf b},\varphi_{\mathbf b})$ with harmonic metric $h_{\mathbf b}$ as in \eqref{eq:harmonic-reference-metric}.
Let $E$ be the smooth bundle underlying $\mathcal E_{\mathbf b}|_{\C}$.
Let $\chi$ be a smooth radial cutoff function which is $1$ on a neighborhood of $0 \in \CP^1$ and $0$ on a neighborhood of $\infty \in \CP^1$.  Define
\begin{equation}\label{eq:cutoff-metric-reference}
 h_0=\diag\bigl(|z|^{-2\alpha_j}e^{ \chi(|z|) v_j(|z|)}\bigr).
\end{equation}
Let $\nabla_0=\nabla_{\mathcal E_{\mathbf b},h_0}$ be the Chern connection and take $\varphi_0=\varphi_{\mathbf b}$.
The cutoff pair gives the reference connection $D_0$ in \eqref{D 0 definition}. However, the pair $(\nabla_0, \varphi_0)$ does not solve Hitchin's equations with background metric $h_0$.
\begin{remark}
There is a lowest $U(1)$-fixed point in \cite{FN21}. View $\mathcal{E}$ as a parabolic bundle with the centered weights \eqref{canonical weight}. At this lowest
fixed point the holomorphic bundle underlying $\mathcal{E}$ is the trivial one $\mathcal{O}^{\oplus K}$.
This is perhaps the easiest fixed point to work with since the splitting frame on $\C=\CP^1-\{\infty\}$ is a good frame at $\infty$.
\end{remark}

Let $S$ be the $K  \times K$ matrix representing the cyclic shift $S e_{j+1}=e_j$, with $e_{K+1}=e_1$ for canonical frames $\{e_j\}$.
Choose an orthonormal eigenbasis of $S$ and let $U$ be the matrix whose
columns are these eigenvectors. Then $U^{-1}SU=\Lambda$, where the
diagonal entries of $\Lambda$ are the $K$th roots of unity.

Set
\begin{equation}\label{eq:ell}
 \ell(u)=U^{-1}\diag(u^{2K\alpha_j}).
\end{equation}
Because $2K\alpha_j\in\mathbb Z$, the powers of $u$ appearing in $\ell$ are single-valued.
On the punctured disk where $\chi=0$,
changing the splitting frame by $\ell$ gives the exact identities
\begin{align}
  \widetilde h_0
    &=(\ell^{-1})^*(s^*h_0)\ell^{-1}=\Id,\\ \nonumber
 \widetilde\nabla_0&= \ell(s^*\nabla_{\mathcal E_{\mathbf b},h_0})\ell^{-1}
    =\dd+\ell\!\left(2K\diag(\alpha_j)\frac{\dd u}{u}\right)\ell^{-1}
          -(\dd\ell)\ell^{-1}=\dd,\\ \nonumber
 \widetilde\varphi_0&= \ell(s^*\varphi_{\mathbf b})\ell^{-1}
    =-2K\,U^{-1}SU\,\frac{\dd u}{u^{2(N+K)+1}}
      =-2K\Lambda\,\frac{\dd u}{u^{2(N+K)+1}}.
\end{align}
 Thus the full cutoff reference is
\begin{equation}
  \widetilde{D}_0=\ell(s^*D_0)\ell^{-1}
   =\dd-2K\Lambda\,\frac{\dd u}{u^{2(N+K)+1}}
       -2K\Lambda^*\,\frac{\dd\bar u}{\bar u^{2(N+K)+1}}.
\end{equation}
\begin{remark}
Note that in the original splitting frame in the region where $\chi\equiv 0$,
\begin{equation}\label{eq:reference-infinity}
 h_0=\diag(|z|^{-2\alpha_j}),\qquad
 \nabla_0=\dd+A_0,\qquad
 A_0=-\diag(\alpha_j)\frac{\dd z}{z}.
\end{equation}
The diagonal factor in $\ell(u)$ removes this apparent dependence on $\mathbf b$ in the corrected frame at infinity.
\end{remark}

\bigskip

We now describe how the harmonic solution  $(\mathcal{E}_{\mathbf{b}}, \varphi_{\mathbf{b}}, h_{\mathbf{b}})$ appears in this unitary frame.
Let $g_0$ be the gauge transformation taking $h_{\mathbf{b}}$ to $h_0$, i.e.
\begin{equation}
  g_0=\diag\!\left(e^{(1-\chi)v_j/2}\right),\qquad
  h_0(g_0s,g_0t)=h_{\mathbf b}(s,t).
\end{equation}

\begin{proposition}\label{prop:transported-fixed-point}
Let $\nabla_{\mathbf b}$ be the Chern connection of
$(\mathcal E_{\mathbf b},h_{\mathbf b})$. Set
\[
  \nabla=g_0\nabla_{\mathbf b}g_0^{-1},\qquad
  \varphi=g_0\varphi_{\mathbf b}g_0^{-1}.
\]

Near infinity, write $r=|u|$, so $|z|=r^{-2K}$. Set
\[
  H(u)=\tfrac12 U^{-1}\diag\!\left(v_j(r^{-2K})\right)U.
\]
In the frame \eqref{eq:ell}, the lifted harmonic fields are
\begin{align}
  \widetilde\nabla
    &=\ell(s^*\nabla)\ell^{-1}
      =\widetilde\nabla_0+\partial H-\dbar H
      =\dd+\partial H-\dbar H,\\ \nonumber
  \widetilde\varphi
    &=\ell(s^*\varphi)\ell^{-1}
      =-2K\,e^H\Lambda e^{-H}\,\frac{\dd u}{u^{2(N+K)+1}}.
\end{align}
In particular, as $u\to0$,
\begin{equation}\label{eq:model}
  \widetilde\nabla - \widetilde\nabla_0=O(r^\infty),\qquad
  \widetilde\varphi- \widetilde\varphi_0=O(r^\infty)\,\dd u .
\end{equation}
That is, the coefficients of the error terms and all their derivatives vanish
to every order at $u=0$.
\end{proposition}

\begin{proof}
The claim about the error follows from \cite{FN21}.
The functions $v_j(|z|)$ decay exponentially in a positive power of $|z|$,
and $|z|v_j'(|z|)\to0$ as $|z|\to\infty$. Integrating the radial Toda equation from infinity
gives rapid decay of $v_j'$. Successive differentiation gives rapid
decay of every higher derivative. Substituting $|z|=|u|^{-2K}$ then
gives the vanishing to all orders in \eqref{eq:model}.
\end{proof}
\subsection{Deck equivariance and weighted configurations}

For an endomorphism-valued form $p$, write
$\widetilde p=\ell(s^*p)\ell^{-1}$.
In the splitting frame write $\nabla_A=\dd+A$. Then
$F_A=\dd A+A\wedge A$, and the covariant exterior
derivative on endomorphism-valued forms is $\dd_A=\dd+[A,\cdot]$.
The connection one-form in the model frame is
\begin{equation}\label{eq:inhomogeneous}
 \widetilde{A}
 =\ell(s^*A)\ell^{-1}-\dd\ell\,\ell^{-1}.
\end{equation}

Let $\zeta=e^{2\pi\ii/(2K)}$ and $\tau_\zeta(u)=\zeta u$.
In the splitting frame, we consider one-forms whose lifts are invariant under $\tau_\zeta$.
Undoing the change of frame by $\ell$ expresses this descent condition as
\begin{equation}\label{eq:deck-equivariance}
 \tau_\zeta^*(\ell^{-1}\widetilde p\,\ell)=\ell^{-1}\widetilde p\,\ell .
\end{equation}
The same condition applies to endomorphisms, including gauge
transformations. For a connection one undoes the frame change
in \eqref{eq:inhomogeneous} before taking the pullback by $\tau_\zeta$.

Fix $0<\delta<1$ sufficiently small as in Section~\ref{sec:bb-sobolev}.
The leading coefficient $-2K\Lambda$ of $\widetilde\varphi_0$ has
distinct eigenvalues. Thus the two summands in the Biquard--Boalch
decomposition are the diagonal part, of order zero, and the
off-diagonal part, of order $2(N+K)+1$.

\begin{definition}[Weighted deformations]\label{def:weighted deformations}
Let $\cV$ consist of endomorphism-valued one-forms on $\C$ of class
$H^1$ on the compact interior whose lifts satisfy
\eqref{eq:deck-equivariance} and belong to $L^{1,2}_{-2+\delta}$ near
$u=0$. Each Euclidean coefficient $f$ of the lifted form must satisfy
\begin{equation}\label{eq:weighted}
 f,\quad \dd f_{\dg},\quad \dd f_{\off},\quad
r^{-(2(N+K)+1)} f_{\off}\ \in L^2_{-2+\delta}.
\end{equation}
Here $f_{\dg}$ and $f_{\off}$ are the diagonal and off-diagonal
parts of $f$ in the model frame.
Pointwise norms use $h_0$  and the Euclidean metric\footnote{The $L^2$ norm of a one-form on a Riemann surface depends only on the conformal class of the metric.} in $u$ on the cover.
In particular, for an endomorphism $M$ the pointwise norm is
$|M|_{h_0}^2=\Tr(MM^{*_{h_0}})$.
\end{definition}

Using the fixed metric $h_0$, write the affine configuration space as
\begin{equation}
 \cA=\bigl\{(\nabla_0+b-b^*,\,\varphi_0+\eta):
 b\in\cV^{0,1},\ \eta\in\cV^{1,0},\ \Tr b=\Tr\eta=0\bigr\}.
\end{equation}
Here $b$ is the $(0,1)$ part of the unitary connection perturbation
$a=b-b^*$, and $*$ denotes the $h_0$-adjoint. Along a path in
$\cA$, write $V=(\dot b,\dot\eta)$ for the variation of
$(\dbar_A,\varphi)$.
Thus the variation of the full pair $(\nabla_A,\varphi)$ is
$(\dot a,\dot\eta)$, where $\dot a=\dot b-\dot b^*$.

\bigskip
We call $(\nabla,\varphi,h_0)$ from
Proposition~\ref{prop:transported-fixed-point} the \emph{transported harmonic
triple}. Note that  its connection
and Higgs field differ from $(\nabla_0,\varphi_0)$ by smooth one-forms
which vanish to all orders on the cover at infinity. Thus
$(\nabla,\varphi)$ is a point of $\cA$ solving Hitchin's equations.

\subsection{Gauge equivalence and infinitesimal deformations}

\begin{definition}[Admissible gauge transformations]\label{def:gauge-group}
The group $\cG$ consists of locally $H^2$, determinant-one,
$h_0$-unitary automorphisms $g$ of $E$ whose lifts $\widetilde g$ satisfy
\[
 (\widetilde D_0\widetilde g)\widetilde g^{-1}
     \in L^{1,2}_{-2+\delta}\qquad\text{near }u=0.
\]
\end{definition}

The local estimates of \cite[Lemma~2.1]{BB04} give an action
of $\cG$ on $\cA$:
\begin{equation}
 g\cdot(\nabla_A,\varphi)
   =(g\nabla_Ag^{-1},g\varphi g^{-1}).
\end{equation}

\begin{definition}[Infinitesimal gauge transformations]\label{def:gauge-algebra}
An infinitesimal gauge transformation is a locally $H^2$,
trace-free $h_0$-skew-Hermitian endomorphism $\xi$ with
$\widetilde D_0\widetilde\xi\in L^{1,2}_{-2+\delta}$ near $u=0$.
At
$(\nabla_A,\varphi)$ the infinitesimal action is
\begin{equation}\label{eq:infinitesimal-gauge}
 v_\xi=(-\dbar_A\xi,[\xi,\varphi]);
\end{equation}
the full connection component is $-\dd_A\xi$.
\end{definition}

\subsection{Analytic moduli space}
We impose Hitchin's equations weakly on $\cA$:
\begin{equation}\label{eq:hitchin}
 F_A+[\varphi,\varphi^*]=0,\qquad \dbar_A\varphi=0.
\end{equation}

\begin{definition}The analytic moduli space $\mathcal{M}_{K,N}^{\mathrm{an}}$ is
\begin{equation}\label{eq:analytic-quotient}
 \cM^{\mathrm{an}}_{K,N}
 =\bigl\{(\nabla_A,\varphi)\in\cA:\text{\eqref{eq:hitchin} holds}\bigr\}/\cG .
\end{equation}
\end{definition}

At a smooth solution, the components of an infinitesimal deformation $V$ satisfy the linearization of Hitchin's equations
\begin{align}
 \dot H:=\dd_A\dot a+[\dot\eta,\varphi^*]
                    +[\varphi,\dot\eta^*]&=0,\label{eq:linearized-curvature}\\
 \dbar_A\dot\eta+[\dot b,\varphi]&=0.\label{eq:linearized-holomorphicity}
\end{align}
The analytic infinitesimal deformation space is the space of
weighted solutions of these equations modulo the vectors
$v_\xi$ in \eqref{eq:infinitesimal-gauge}.
For the ramified quotient, we assume that this deformation space represents the tangent space on the smooth locus. In the proof of Theorem~\ref{cor:moduli-moment-map} we use the representatives obtained by differentiating local families of solutions, as specified in Remark~\ref{rem:park}.

\bigskip

We now describe the conjectured hyperk\"ahler structure on the analytic moduli space.
For
endomorphism-valued one-forms $p,q$, set
\begin{equation}\label{eq:tangent-pairing}
 \ipr{p}{q}=\frac1\pi\int_{D_R}\Tr(p\wedge\star q^*).
\end{equation}
Here $*$ takes the $h_0$-adjoint and conjugates the differential, while
$\star$ is the Hodge star, with $\star\dd z=-\ii\dd z$ and
$\star\dd\bar z=\ii\dd\bar z$. We omit $R$ for the full-plane pairing and write $\norm p^2=\ip p p$.
The weighted norm bounds the ordinary $L^2$ norm:

\begin{lemma}\label{lem:weight L 2 norm}
Every weighted one-form is in $L^2$, with $\norm p_{L^2}\le C\norm p_{\cV}$.
\end{lemma}

\begin{proof}
Near $u=0$, let $f$ be a diagonal coefficient multiplied by a cutoff supported
in $r<1$. Integrating $\partial_r(r^{2-2\delta}|f|^2)$ on an annulus
and applying Cauchy--Schwarz gives
$\norm{r^{-\delta}f}_{L^2}\le (1-\delta)^{-1}
\norm{r^{1-\delta}\partial_r f}_{L^2}$ after passage to the inner limit.
The right side is controlled by \eqref{eq:weighted} and the ordinary
$H^1$ norm on the cutoff annulus. For an off-diagonal coefficient,
\eqref{eq:weighted} already gives $r^{-2(K+N)-\delta}f_{\off}\in L^2$.
The estimates descend since the cover is finite and $\ell$ is an isometry.
\end{proof}

For variations $V=(\dot b,\dot\eta)$ and $W=(\dot b',\dot\eta')$ of
$(\dbar_A,\varphi)$, write
$\ip V W=\ip{\dot b}{\dot b'}+\ip{\dot\eta}{\dot\eta'}$.
With our normalization, the real metric, the Higgs-bundle complex
structure, and the associated two-form on $\cA$ are
\begin{align}\label{eq:tangent-metric-form}
 g_{L^2}(V,W)&=2\Rea\ip V W, \\ \nonumber
 IV&=(\ii\dot b,\ii\dot\eta),\\ \nonumber
 \omega_I(V,W)&=g_{L^2}(IV,W)=-2\Ima\ip V W .
\end{align}

\begin{lemma}\label{lem:configuration-form}
The admissible unitary gauge group $\cG$ preserves the form $\omega_I$
in \eqref{eq:tangent-metric-form}.
The form $\omega_I$ is \emph{weakly symplectic}, meaning that it is closed and, at each
$B\in\cA$, the map $V\mapsto\omega_I(V,\cdot)$ from $T_B\cA$ to its
continuous real dual is injective.

At a smooth solution, restrict $\omega_I$ to the space of smooth $L^2$
variations satisfying the linearized curvature equation \eqref{eq:linearized-curvature}.
The kernel of this restricted form contains the image of the infinitesimal
unitary gauge action $\xi\mapsto v_\xi$ for smooth bounded trace-free
$h_0$-skew-Hermitian $\xi$ with $v_\xi\in L^2$.
 \end{lemma}
\begin{proof} We prove the interesting aspects of this lemma.
The form is
continuous in the weighted norm by Lemma \ref{lem:weight L 2 norm}. Injectivity
follows since $\omega_I(V,IV)=2\norm V_{L^2}^2>0$
for every $V\ne0$.

For a compactly supported $\xi$, integration by parts gives
\begin{equation}
 \omega_I(v_\xi,V)=-\frac1\pi\int_{\C}\Tr(\xi\dot H)=0
\end{equation}
by the linearized curvature equation \eqref{eq:linearized-curvature}.
This also holds for a smooth bounded $\xi$ with $v_\xi\in L^2$.
Take logarithmic cutoffs $\chi_R$ equal to one on $D_R$ and zero
outside $D_{R^2}$, with $\norm{\dd\chi_R}_{L^2}=O((\log R)^{-1/2})$.
Then $v_{\chi_R\xi}=\chi_Rv_\xi-((\dbar\chi_R)\xi,0)\to v_\xi$
in $L^2$, so the pairing still vanishes.
\end{proof}
We assume the following statement about the analytic moduli space.
\begin{conjecture}
  The analytic moduli space $\cM^{\mathrm{an}}_{K,N}$ is hyperk\"ahler with the K\"ahler form $\omega_I$ and complex structure $I$ described above.
\end{conjecture}
This will be proved in
Yongmin Park's forthcoming PhD dissertation.

On the smooth locus of the analytic quotient, with the
tangent-space description above, the metric and K\"ahler form are
computed by \eqref{eq:tangent-metric-form} on the $L^2$-harmonic
representatives of the two tangent classes.

\begin{remark}[Local representatives on the smooth locus]\label{rem:park}
On the smooth locus we assume there are local families of solution representatives depending
smoothly on the moduli parameters in the weighted topology, with both
the solutions and their tangent variations smooth on $\C$.
We assume that evaluating \eqref{eq:tangent-metric-form} on two tangent variations in such a local family gives the quotient K\"ahler form on their classes.
We also assume that the induced circle action is smooth.
\end{remark}

\section{The circle action and its moment map}\label{alt:section}

The modified circle action fixes the cutoff pair $(\nabla_0,\varphi_0)$,
even though the pair need not solve Hitchin's equations. With this pair
as the origin of $\cA$, the circle acts linearly on perturbations. We compute the generator of
this linear action and use the form $\omega_I$ of
\eqref{eq:tangent-metric-form} to obtain a quadratic formula for its moment map $\murel$ on $\mathcal{A}$. In Section \ref{sec:proof of main theorem}, we show $\murel$ descends to $ \cM^{\mathrm{an}}_{K,N}$.

\subsection{The corrected circle action}
For the base rotation $\rho_{\ii\tau}$ in \eqref{eq:algebraic-action}, define the lift in the splitting frame by
\begin{equation}
 G=\ii c\diag(\alpha_j),\qquad
 S_\tau p=e^{\tau G}(\rho_{\ii\tau}^*p)e^{-\tau G}.
\end{equation}
The matrix $e^{\tau G}$ is constant on $\C$ and is $h_0$-unitary.
The corrected $U(1)$-action on $\mathcal{A}$ is
\begin{equation}\label{alt:action}
 F_\tau(\nabla_A,\varphi)
  =(S_\tau\nabla_A,e^{\ii\tau}S_\tau\varphi).
\end{equation}

\begin{proposition}\label{alt:fixed}
Equation~\eqref{alt:action} defines a strongly continuous action of
$\R/2\pi(K+N)\mathbb Z$ on $\cA$. It fixes the cutoff reference
$(\nabla_0,\varphi_0)$ and its associated harmonic triple. In the
affine coordinates of Section~\ref{sec:configuration} its action is
\begin{equation}
 (b,\eta)\longmapsto(S_\tau b,e^{\ii\tau}S_\tau\eta).
\end{equation}
The action preserves Hitchin's equations and induces the circle action
on the analytic quotient.
\end{proposition}

\begin{proof}
The radial, diagonal metric $h_0$ has a rotation-invariant Chern
connection $\nabla_0$ that commutes with $e^{\tau G}$.
On the $(j,j+1)$ entry $z^{b_j}\dd z$ of $\varphi_0$, the total phase is
\[
 e^{\ii\tau[1+c(\alpha_j-\alpha_{j+1}-b_j-1)]}=1
\]
by the weight relation \eqref{eq:weights}. Thus $S_\tau\nabla_0=\nabla_0$
and $e^{\ii\tau}S_\tau\varphi_0=\varphi_0$. Subtracting this fixed pair
gives the formula on perturbations.  (Note that the same calculation applies to
the radial, diagonal harmonic metric, and the isometry $g_0$ of
Proposition~\ref{prop:transported-fixed-point} commutes with rotation
and $e^{\tau G}$. Hence the transported harmonic triple is fixed as well.)

On the ramified cover, let $R_\tau(u)=e^{\ii\tau/(2(K+N))}u$.
Then $s\circ R_\tau=\rho_{\ii\tau}\circ s$ and
$\ell(R_\tau u)=\ell(u)e^{\tau G}$ by \eqref{eq:ell}. In the model
frame the action is therefore ordinary rotation together with Higgs rescaling,
\[
 (\widetilde\nabla,\widetilde\varphi)\longmapsto
 (R_\tau^*\widetilde\nabla,e^{\ii\tau}R_\tau^*\widetilde\varphi).
\]
Rotation preserves the diagonal and off-diagonal splitting, the radial
weights in \eqref{eq:weighted}, and deck equivariance.
This proves preservation
and strong continuity on $\cV$. The group law follows from
\eqref{alt:action}. By \eqref{eq:weights}, $K(\alpha_j-\alpha_{j+1})$
is integral, so $e^{2\pi(K+N)G}$ is scalar and the action is
$2\pi(K+N)$-periodic.

Base rotation, unitary conjugation, and Higgs rescaling by a unit
complex number preserve Hitchin's equations. To see that the circle acts on
gauge-equivalence classes, we show that if two configurations differ by
$g\in\cG$, their rotations differ by $S_\tau g$, which is again admissible.
For each configuration
$B$, $F_\tau(g\cdot B)=(S_\tau g)\cdot F_\tau(B)$. An $H^2_{\rm loc}$
determinant-one unitary transformation is admissible precisely when
it carries the cutoff pair into $\cA$ (Definition~\ref{def:gauge-group}).
Since $F_\tau$ fixes that pair, $S_\tau$ preserves $\cG$.
\end{proof}

\subsection{The infinitesimal action}
Define $\cL$ to be the infinitesimal generator of $S_\tau$ on smooth
endomorphism-valued one-forms. Writing $z=|z|e^{\ii\vartheta}$, we have
\begin{equation}\label{alt:rotation-operator}
 \cL p := \left.\frac{\dd}{\dd\tau}\right|_{\tau=0} S_\tau p
       = [G,p]-c\Lie_{\partial_\vartheta}p .
\end{equation}
Here $\Lie_{\partial_\vartheta}$ is the Lie derivative along the angular vector field.
The Higgs phase in \eqref{alt:action} contributes $\ii\eta$, giving the full generator
\begin{equation}\label{alt:gen}
 X(b,\eta)=\bigl(\cL b,(\cL+\ii)\eta\bigr).
\end{equation}
For later use, the cutoff symmetries in the splitting frame give

\begin{equation}
\Lie_{\partial_\vartheta}h_0=\Lie_{\partial_\vartheta}A_0=0, \hspace{0.3cm} , \dd_{A_0}G=0, \hspace{0.3cm} \textit{and } \cL\varphi_0=-\ii\varphi_0.
\label{rotational invariance}
\end{equation}

\begin{lemma}\label{lem:circle-estimate}
For every $p\in\cV$,
\begin{equation}\label{alt:estimate}
 \norm p_{L^2}+\norm{\cL p}_{L^2}\le C\norm p_{\cV}.
\end{equation}
For smooth one-forms of the same type on a centered closed disk, $\cL$ satisfies
\begin{equation}\label{alt:skew}
 \ipr{\cL p}{q}+\ipr p{\cL q}=0 .
\end{equation}
This skew-symmetry holds on $\C$ for $p,q\in\cV$ of the same type. Taking
$q=p$ shows that $-\ii\ip{\cL p}{p}$ is real, as needed for the moment map.
\end{lemma}

\begin{proof}
Section~\ref{sec:configuration} bounds $\norm p_{L^2}$. In the model frame,
$\widetilde{\cL p}=(2(K+N))^{-1}\Lie_{\partial_\theta}\widetilde p$,
where $u=re^{\ii\theta}$. Each coefficient $f$ of $\widetilde p$ contributes
terms bounded by $C(r|\dd f|+|f|)$. Equation~\eqref{eq:weighted}
controls $r\,\dd f$ in $L^2$ since $r\le r^{1-\delta}$ for $r<1$.
The cover is finite and $\ell$ is isometric, so the bound descends.
On the compact interior it follows from the $H^1$ norm.

Rotation preserves $D_R$ and its Hodge star, and the lift preserves $h_0$.
Differentiating $\ipr{S_\tau p}{S_\tau q}=\ipr p q$ gives \eqref{alt:skew}.
Local $H^1$ approximation extends the disk identity to weighted forms, and
\eqref{alt:estimate} allows $R\to\infty$.
\end{proof}

For $p\in\cV$, local $H^1$ approximation on disks identifies the difference
quotient $(S_\tau p-p)/\tau$ with the average $\int_0^1 S_{s\tau}(\cL p)\,\dd s$.
As $\tau\to0$ this average converges to $\cL p$ in $L^2(\C)$, since
$\cL p\in L^2$ by \eqref{alt:estimate} and $S_t$ is strongly continuous there.
Thus every weighted configuration has an $L^2$ orbit velocity $X$, which
suffices to evaluate $-\omega_I(X,V)$. For $X$ to be the orbit's tangent
vector in $\cA$, the difference quotients must converge in the stronger
$\cV\oplus\cV$ norm.

\subsection{The relative moment map}

Write $v=(b,\eta)$ for the perturbation from the cutoff pair $(\nabla_0,\varphi_0)$.
Since the action is linear in $v$, its generator $X(v)$ in \eqref{alt:gen}
is linear as well. Define the relative functional by
\begin{equation}\label{alt:mu}
 \murel(v)=-\tfrac12\omega_I(X(v),v)
 =\norm{\eta}^2-\ii\ip{\cL\eta}{\eta}-\ii\ip{\cL b}{b}.
\end{equation}
We use the $L^2$ extension of \eqref{eq:tangent-metric-form} when the generator is only in $L^2$.

\begin{proposition}\label{prop:circle-hamiltonian}
The functional $\murel$ is a real, smooth quadratic function on $\cA$.
For every weighted variation $V=(\dot b,\dot\eta)$,
\begin{equation}\label{alt:dmu}
 (\dd\murel)_v(V)=-\omega_I(X(v),V)
 =2\Ima\bigl(\ip{\cL b}{\dot b}+
                  \ip{(\cL+\ii)\eta}{\dot\eta}\bigr).
\end{equation}
All the pairings in \eqref{alt:mu} and \eqref{alt:dmu} are absolutely
convergent. Wherever the orbit is differentiable in the weighted
topology, \eqref{alt:dmu} is the moment-map identity
$\dd\murel=-\iota_X\omega_I$.
\end{proposition}

\begin{proof}
By \eqref{alt:estimate} and Cauchy--Schwarz, $(v,V)\mapsto
-\omega_I(X(v),V)$ is a continuous real bilinear form on weighted
perturbations. The integration-by-parts identity \eqref{alt:skew}
makes $\ip{\cL p}{p}$ purely imaginary. Since the pairing is linear in
its first slot, we obtain the expansion in \eqref{alt:mu}.
The same identity, applied to both components of \eqref{alt:gen},
gives $\omega_I(X(V),v)=\omega_I(X(v),V)$. The two terms obtained
by differentiating $-\tfrac12\omega_I(X(v),v)$ are thus equal,
which proves \eqref{alt:dmu}.
\end{proof}

It is not immediately clear that $\murel$ is $\mathcal{G}$-invariant. Corollary \ref{cor:maincor} proves that $\murel$ is $\mathcal{G}$-invariant
on the solution locus.

\section{Proof of the Main Theorem}\label{sec:proof of main theorem}

We compare $\murel$ with the regularized Higgs norm $\muFN$ on smooth
solutions of Hitchin's equations. Since each finite-disk integral
$\mu_{\mathrm{FN},R}$ is gauge invariant, this comparison will show that
$\murel$ is independent of the choice of smooth representative.

For $R>0$, write $\mu_{\mathrm{FN},R}$ and $\mu_{\mathrm{rel},R}$ for the
integrals defining $\muFN$ and $\murel$ restricted to $D_R$,
including the model subtraction in $\mu_{\mathrm{FN},R}$.

We first prove the following relation on the finite disks.
\begin{theorem}\label{thm:radial}
For a smooth solution in the affine configuration space $\mathcal{A}$, write
$A_\vartheta=\iota_{\partial_\vartheta}A$ for the
angular connection coefficient and set
\begin{align}
 \mu_{\mathrm{FN},R}&=\norm{\varphi}_R^2-Q(R),&
 Q(R)&=2KcR^{2/c},\label{eq:energy}\\
 \mu_{\mathrm{rel},R}&=\norm{\eta}_R^2-\ii\ipr{\cL\eta}{\eta}
                            -\ii\ipr{\cL b}{b},\label{eq:M}\\
 \Psi_A&=G+cA_\vartheta,&
 k(R)&=\frac1{2\pi c}\int_0^{2\pi}
       \Tr(\Psi_A^2)\rvert_{Re^{\ii\vartheta}}\,\dd\vartheta.\label{eq:k}
\end{align}

Then, for every $R>0$,
\begin{equation}\label{eq:radial}
 \mu_{\mathrm{FN},R}-\frac{cR}{2}\frac{\dd}{\dd R}\mu_{\mathrm{FN},R}=\mu_{\mathrm{rel},R}+c\norm{\alpha}^2+k(R).
\end{equation}
All identities used to obtain \eqref{eq:radial} are finite-disk
identities in the fixed smooth global frame.
\end{theorem}

This section uses Hitchin's equations and the reference symmetries.
Define, with counterclockwise orientation in the $z$-plane,
\begin{equation}\label{eq:H}
 H_R(\varphi)=\oint_{\partial D_R}
              \Tr\bigl((\iota_{\partial_\vartheta}\varphi)\star\varphi^*\bigr).
\end{equation}
The proof first reduces the bulk terms to boundary terms, then
recognizes \eqref{eq:H} as a radial derivative.

\begin{proof}

We establish four claims and combine them to prove the theorem.

\subsection*{Claim 1}\label{lem:Removing the reference Higgs field}
{\em On every finite disk,
\begin{equation}\label{eq:shift}
 \norm{\varphi}_R^2-\ii\ipr{\cL\varphi}{\varphi}
 =\norm{\eta}_R^2-\ii\ipr{\cL\eta}{\eta}.
\end{equation}}

Expand $\varphi=\varphi_0+\eta$, use
$\cL\varphi_0=-\ii\varphi_0$, and apply
the finite-disk skew-symmetry \eqref{alt:skew} of
Lemma~\ref{lem:circle-estimate} to the cross terms. All terms involving
$\varphi_0$ cancel on $D_R$.

\subsection*{Claim 2}\label{lem:gauge}
{\em For a solution of \eqref{eq:hitchin},
\begin{equation}\label{eq:gaugephi}
 \ii\ipr{[G,\varphi]}{\varphi}
 =\frac1\pi\int_{D_R}\Tr(GF_A).
\end{equation}
Moreover,
\begin{equation}\label{eq:gaugecancel}
 \ii\ipr{[G,b]}b+\frac1\pi\int_{D_R}\Tr(GF_A)
 =\frac1\pi\oint_{\partial D_R}\Tr(GA).
\end{equation}}

Cyclicity gives
$\Tr([G,\varphi]\wedge\varphi^*)=\Tr(G[\varphi,\varphi^*])$.
Since $\star\varphi^*=\ii\varphi^*$, the curvature equation gives
\eqref{eq:gaugephi}. Similarly, $\star b^*=-\ii b^*$ and
$a=b-b^*$ give
\[
 \ii\ipr{[G,b]}b
 =-\frac1\pi\int_{D_R}\Tr(Ga\wedge a).
\]
Expand $F_A=F_{A_0}+\dd_{A_0}a+a\wedge a$ and use
$\dd_{A_0}G=0$. The sum on the left of
\eqref{eq:gaugecancel} becomes
\[
 \frac1\pi\int_{D_R}\Tr(GF_{A_0})
 +\frac1\pi\oint_{\partial D_R}\Tr(Ga).
\]
Because $G$ is constant, $\dd_{A_0}G=0$ also implies
$[A_0,G]=0$ and
$\Tr(GA_0\wedge A_0)=0$. Hence
$\Tr(GF_{A_0})=\dd\Tr(GA_0)$.
The reference frame is smooth on the whole disk. Stokes' theorem on $D_R$ gives \eqref{eq:gaugecancel}, which proves Claim~2.

\subsection*{Claim 3}\label{lem:covariant}
{\em For a solution,
\begin{equation}\label{eq:angularphi}
 \ipr{\Lie_{\partial_\vartheta}\varphi}{\varphi}
 =\frac1\pi H_R(\varphi)
   +\frac{\ii}{\pi}\int_{D_R}
       \Tr\bigl((\iota_{\partial_\vartheta}A)F_A\bigr).
\end{equation}}

On a curve $\dd_A\varphi=\dbar_A\varphi=0$. The covariant Cartan formula gives
\[
 \Lie_{\partial_\vartheta}\varphi=\dd_A(\iota_{\partial_\vartheta}\varphi)
                   -[\iota_{\partial_\vartheta}A,\varphi].
\]
The adjoint holomorphicity equation implies
$\dd_A\star\varphi^*=0$, so the first term pairs to the boundary
integral. The second pairs to
$-(\ii/\pi)\int\Tr((\iota_{\partial_\vartheta}A)[\varphi,\varphi^*])$.
Applying the curvature equation proves Claim~3.

\subsection*{Claim 4}\label{lem:connection}
{\em For the angular coefficient $A_\vartheta$, one has
\begin{align}
 2\Tr(A_\vartheta F_A)
 &=\dd\Tr(A_\vartheta A)
    -\Tr((\Lie_{\partial_\vartheta}A)\wedge A),\label{eq:CS}\\
 \int_{D_R}\Tr((\Lie_{\partial_\vartheta}A)\wedge A)
 &=-2\pi\ii\,\ipr{\Lie_{\partial_\vartheta}b}b.\label{eq:rotationcancel}
\end{align}}

Cartan's formula and contraction of the identically zero
three-form $\Tr(A\wedge\dd A)$ give
\[
 \dd\Tr(A_\vartheta A)
 =\Tr((\Lie_{\partial_\vartheta}A)\wedge A)+2\Tr(A_\vartheta\,\dd A).
\]
On a surface, $\Tr(A_\vartheta\,A\wedge A)=0$:
in Cartesian coordinates $z=x+\ii y$, writing $A=A_x\dd x+A_y\dd y$ expresses this term as a linear
combination of $\Tr(A_x[A_x,A_y])$ and $\Tr(A_y[A_x,A_y])$.
This proves \eqref{eq:CS}.

For \eqref{eq:rotationcancel}, use $\Lie_{\partial_\vartheta}A_0=0$.
The cross term integrates to
$\int_{D_R}\Lie_{\partial_\vartheta}\Tr(a\wedge A_0)=0$.
Thus the left side is $\int\Tr((\Lie_{\partial_\vartheta}a)\wedge a)$.
Set $J=\int\Tr((\Lie_{\partial_\vartheta}b)\wedge b^*)$.
Expanding $a=b-b^*$ and using
$\int\Lie_{\partial_\vartheta}\Tr(b\wedge b^*)=0$ gives $-2J$.
Since $\ipr{\Lie_{\partial_\vartheta}b}b=-\ii J/\pi$, this is exactly
\eqref{eq:rotationcancel}. This establishes Claim 4.

Finally, we prove the theorem. Combining Claim 2 and Claim 3 gives
\begin{align*}
 &\ii\ipr{\cL\varphi}{\varphi}+\ii\ipr{\cL b}b\\
 &\quad=
 \frac1\pi\oint\Tr(GA)
 +\frac c\pi\int\Tr(A_\vartheta F_A)
 -\ii c\,\ipr{\Lie_{\partial_\vartheta}b}b-\frac{\ii c}{\pi}H_R(\varphi).
\end{align*}
By equations~\eqref{eq:CS} and \eqref{eq:rotationcancel}, the remaining
angular bulk terms cancel. Therefore
\[
 \ii\ipr{\cL\varphi}{\varphi}+\ii\ipr{\cL b}b
 =\frac1\pi\oint\Tr(GA)
  +\frac c{2\pi}\oint\Tr(A_\vartheta A)
  -\frac{\ii c}{\pi}H_R(\varphi).
\]
On $\partial D_R$, $A=A_\vartheta\,\dd\vartheta$.
Completing the square under the trace\footnote{Here this means
\[
 \Tr(GA_\vartheta)+\frac c2\Tr(A_\vartheta^2)
 =\frac1{2c}\Tr\bigl((G+cA_\vartheta)^2\bigr)-\frac1{2c}\Tr(G^2).
\]
The cross terms combine by cyclicity of the trace:
$\Tr(GA_\vartheta)=\Tr(A_\vartheta G)$.
For skew-Hermitian matrices the real inner product
is $(U,V)=-\Tr(UV)$, so the completed square satisfies
$\Tr((G+cA_\vartheta)^2)=-|G+cA_\vartheta|_{h_0}^2$.
After division by $\pi$ and integration in $\vartheta$, the remaining
term $-\Tr(G^2)/(2c)$ gives $c\norm{\alpha}^2$.} gives
\begin{equation}\label{eq:square}
 \ii\ipr{\cL\varphi}{\varphi}+\ii\ipr{\cL b}b
 =k(R)+c\norm{\alpha}^2-\frac{\ii c}{\pi}H_R(\varphi),
\end{equation}
because $\Tr(G^2)=-c^2\norm{\alpha}^2$.

By \eqref{eq:shift} in Claim 1, the left side of \eqref{eq:square}
is $\norm{\varphi}_R^2-\mu_{\mathrm{rel},R}$.
If $\varphi=\Phi\,\dd z$, direct parametrization gives
\[
 H_R(\varphi)
 =\ii R^2\int_0^{2\pi}\Tr(\Phi\Phi^*)\,\dd\vartheta
 =\frac{\ii\pi R}{2}\frac{\dd}{\dd R}\norm{\varphi}_R^2.
\]
Finally $Q-(cR/2)Q'=0$, since $Q(R)=2KcR^{2/c}$.
Substitution in \eqref{eq:square} yields \eqref{eq:radial}.
\end{proof}

\begin{remark}
The endomorphism $\Psi_A$ is the bundle component of the corrected
rotation measured by the connection. In the model frame it satisfies
\[
 \ell(s^*\Psi_A)\ell^{-1}
 =-\frac c{2K}\,\iota_{\partial_\theta}\widetilde{A},
\]
because the transformed $G$ cancels
$-\frac{c}{2K}\,\iota_{\partial_\theta}(\dd\ell\,\ell^{-1})$ in
\eqref{eq:inhomogeneous}. For the cutoff connection, $\Psi_{A_0}=G+c\,\iota_{\partial_\vartheta}A_0$
vanishes throughout the exterior where $\chi=0$. Indeed, by
\eqref{eq:reference-infinity} its $j$th diagonal entry is
$\ii c\alpha_j-c\alpha_j(\dd z/z)(\partial_\vartheta)=0$.

A varying holomorphic frame would change the lift as well as the
connection. Let $\varphi_{\mathrm{hol}}$ be the Higgs field in that
frame and let $g$ be the change to the fixed frame, so that
$\varphi=g\varphi_{\mathrm{hol}}g^{-1}$. Then
\[
 g^{-1}(\cL\varphi)g
 =[g^{-1}Gg-cg^{-1}(\partial_\vartheta g),\varphi_{\mathrm{hol}}]
       -c\Lie_{\partial_\vartheta}\varphi_{\mathrm{hol}}.
\]
The fixed-frame proof retains this contribution through the
connection rotation cancellation.
\end{remark}

We now integrate the radial identity in Theorem \ref{thm:radial}. The deformation bounds
control its connection boundary term and rule out the growing
homogeneous solution.

We now bound the error in approximating $\murel + c \norm{\alpha}^2$ by $\mu_{\mathrm{FN}, R}$. Throughout the theorem and its proof, set $\nu=2/c$.

\begin{theorem}[An error bound for the disk integrals]\label{thm:convergence}
For every admissible smooth solution, let $\mu_{\mathrm{FN},R},\mu_{\mathrm{rel},R},k$ be as in
Theorem~\ref{thm:radial}. Then
\begin{equation}\label{eq:tail-estimate}
 \left|\mu_{\mathrm{FN},R}-\murel-c\norm{\alpha}^2\right|
 \leq \sup_{s\geq R}|\mu_{\mathrm{rel},s}-\murel|
       +\nu\int_R^\infty |k(s)|\,\frac{\dd s}{s}
\end{equation}
for all sufficiently large $R$. Both terms on the right tend to zero as $R \to \infty$.
\end{theorem}

\begin{proof}
We first establish two claims toward the final proof.

\subsection*{Claim 1}
{\em For every admissible configuration,
\begin{equation}\label{eq:growth}
 \mu_{\mathrm{FN},R}=O(R^{1/c})=o(R^\nu).
\end{equation}}

Expanding $\varphi=\varphi_0+\eta$ gives
\[
 \mu_{\mathrm{FN},R}=\norm{\varphi_0}_R^2-Q(R)
       +2\Rea\ipr{\eta}{\varphi_0}+\norm{\eta}_R^2.
\]
On the exterior the squared norm of the $\dd z$-coefficient of
$\varphi_0$ is $K|z|^{2N/K}$. Hence $\norm{\varphi_0}_R^2-Q(R)$ is
constant for large $R$, and $\norm{\varphi_0}_R=O(R^{1/c})$.
Since $\eta\in L^2$ by \eqref{alt:estimate}, Cauchy--Schwarz bounds
the cross term by $2\norm{\eta}_{L^2}\norm{\varphi_0}_R$, and the final
term is bounded. As $\nu=2/c$, this gives $R^{-\nu}\mu_{\mathrm{FN},R}\to0$.

\subsection*{Claim 2}
{\em For every admissible configuration and every sufficiently large $R_0$,
\begin{equation}\label{eq:logtail}
 \int_{R_0}^\infty |k(R)|\,\frac{\dd R}{R}<\infty.
\end{equation}}

Choose $R$ large enough that $\chi=0$ on $|z|>R$. There
$\Psi_{A_0}=0$, so $\Psi_A=c\,a(\partial_\vartheta)$. Since $a(\partial_\vartheta)$
is $h_0$-skew-Hermitian, \eqref{eq:k} gives
$|k(s)|=(c/2\pi)\int_0^{2\pi}|a(\partial_\vartheta)|_{h_0}^2\,\dd\vartheta$
on $|z|=s>R$. Using $|a(\partial_\vartheta)|_{h_0}\le s|a|$ and Euclidean
area $\mathrm{dvol}=s\,\dd s\,\dd\vartheta$, we obtain
\[
 \int_R^\infty |k(s)|\,\frac{\dd s}{s}
 \le \frac{c}{2\pi}\int_{|z|>R}|a|^2\,\mathrm{dvol}
 \longrightarrow 0 ,
\]
because $a=b-b^*\in L^2$ by \eqref{alt:estimate}.

By Proposition~\ref{prop:circle-hamiltonian},
$\mu_{\mathrm{rel},s}\to\murel$. Multiply \eqref{eq:radial} by
$-\nu s^{-\nu-1}$ and integrate from $R$ to infinity. The left side is
the derivative of $s^{-\nu}\mu_{\mathrm{FN},s}$, whose boundary value
at infinity vanishes by Claim~1. Since
$\nu\int_R^\infty (R/s)^\nu\,\dd s/s=1$, subtracting
$\murel+c\norm{\alpha}^2$ gives
\[
 \mu_{\mathrm{FN},R}-\murel-c\norm{\alpha}^2
 =\nu\int_R^\infty \left(\frac Rs\right)^\nu
   \bigl(\mu_{\mathrm{rel},s}-\murel+k(s)\bigr)\,\frac{\dd s}{s}.
\]
For fixed $R>0$, the measure $\nu(R/s)^\nu\,\dd s/s$ has total mass one
on $[R,\infty)$. Thus the contribution from
$\mu_{\mathrm{rel},s}-\murel$ is bounded in absolute value by
$\sup_{s\ge R}|\mu_{\mathrm{rel},s}-\murel|$. For the $k$ term,
$(R/s)^\nu\le 1$ gives the second term of \eqref{eq:tail-estimate}.
The first bound tends to zero by convergence of $\mu_{\mathrm{rel},s}$
and the second by Claim~2. Since
$\mu_{\mathrm{FN},R}$ is exactly the finite-disk regularization in
\eqref{eq:FN-intro}, this proves the comparison.
\end{proof}

We now immediately have

\begin{corollary}[Consequence of Theorem~\ref{thm:convergence}]\label{cor:maincor}
For every admissible smooth solution, the regularized limit exists and satisfies
\begin{equation}\label{eq:main-body}
 \lim_{R\to\infty}\mu_{\mathrm{FN},R}=\muFN=\murel+c\norm{\alpha}^2 .
\end{equation}
Consequently, $\murel$ is invariant under $\mathcal{G}$ and descends to $\cM_{K,N}^{\mathrm{an}}$.
\end{corollary}

\begin{proof}
Equation \eqref{eq:main-body} is immediate from the two theorems in this section. Under the assumptions of Remark~\ref{rem:park}, every class on the
smooth locus admits such a representative. The last statement follows since unitary conjugation preserves the trace in \eqref{eq:FN-intro} on each
disk, and the model subtraction is fixed. Thus the limit $\muFN$, and therefore $\murel$, is gauge invariant.
\end{proof}

Finally, we prove the Main Theorem \ref{cor:moduli-moment-map}.

\begin{proof}[Proof of Theorem~\ref{cor:moduli-moment-map}]
 By Corollary~\ref{cor:maincor}, $\muFN=\murel+c\norm{\alpha}^2$ on solutions. Proposition~\ref{prop:circle-hamiltonian}
therefore gives smoothness in the weighted local solution families of
Remark~\ref{rem:park}, as well as the moment map condition. It remains to show that $\omega_I$ is independent of choice of representatives.

 Fix a smooth solution of Hitchin's equations \eqref{eq:hitchin} on the
smooth locus, and write $v=(b,\eta)$ for its affine coordinates relative
to the cutoff pair. Let $V$ represent a tangent vector at its gauge
class $[v]$. Write $v_\tau$ for the affine coordinates of the rotated
solution. The derivative of $v_\tau$ at $\tau=0$ in $L^2$ is $X=X(v)$.
In a smooth local family through $v$, let $\widehat{v}_\tau$ represent
the same gauge class $[v_\tau]$ with $\widehat{v}_0 =v$, and let $Y$ be the derivative of
$\widehat v_\tau$ at $\tau=0$ in the weighted topology.
Both paths project to the same circle orbit in the moduli space.
Differentiating the rotation introduces the Lie derivative in
\eqref{alt:rotation-operator}, which costs one derivative. Thus
Lemma~\ref{lem:circle-estimate} only gives $X\in L^2$.
However, by the assumption we make in Remark~\ref{rem:park}, $Y$ belongs to the weighted space
$\cV^{0,1}\oplus\cV^{1,0}$ and represents the infinitesimal generator
of the circle action on the moduli space.
We need to prove that $\omega_I(Y-X, V)=0$. To do this,
we will approximate $Y-X$ in $L^2$ by the infinitesimal
gauge variations of Lemma~\ref{lem:configuration-form}.

Write $(\nabla_A,\varphi)$ for the solution represented by $v$ and,
for any endomorphism $s$, set
\[T(s)=(-\dbar_A s,[s,\varphi]).\]
\noindent For each small $\tau\ne0$ choose
$g_\tau\in\cG$ with $\widehat v_\tau=g_\tau\cdot v_\tau$.
We need no differentiability of $g_\tau$ in $\tau$\footnote{If we
could choose $g_\tau=g(\tau,z)$ smoothly in $(\tau,z)$ with $g(0,z)=\Id$,
we could simply differentiate $\widehat v_\tau=g_\tau\cdot v_\tau$
at $\tau=0$. Writing $\xi=\partial_\tau g(0,\cdot)$, we would obtain
$Y-X=(-\dbar_A\xi,[\xi,\varphi])=v_\xi$. Since $v_\xi=Y-X\in L^2$,
Lemma~\ref{lem:configuration-form} would then give $\omega_I(Y-X,V)=0$
provided $\xi$ were bounded on $\C$ with respect to $h_0$.}.  The gauge transformation law gives
\[
 T(g_\tau)=(\widehat v_\tau-v)g_\tau-g_\tau(v_\tau-v)
 =O(|\tau|)\quad\text{in }L^2.
\]
By unitarity, the same bound holds for $\dd_Ag_\tau$.
Thus, by local Rellich compactness, a subsequence converges
almost everywhere to a unitary stabilizer $q$ of $v$.
Replacing $g_\tau$ by $g_\tau S_\tau(q^{-1})$, we may
assume $g_\tau\to\Id$ almost everywhere.
Dividing by $\tau$ and applying dominated convergence
to the limiting fields, we obtain in $L^2$
\[
 \frac{T(g_\tau)}{\tau}\longrightarrow Y-X,\qquad
 \frac{T(g_\tau^{-1})}{\tau}
 =-g_\tau^{-1}\frac{T(g_\tau)}{\tau}g_\tau^{-1}
 \longrightarrow X-Y.
\]
Let $\xi_\tau$ be the trace-free part of
$(g_\tau-g_\tau^{-1})/(2\tau)$. Since $T$ commutes with taking
trace-free parts and $Y-X$ is trace-free,
\[
 v_{\xi_\tau}=T(\xi_\tau)\longrightarrow Y-X\qquad\text{in }L^2.
\]
For each fixed $\tau\ne0$, $\xi_\tau$ is smooth, bounded and
$h_0$-skew-Hermitian, so Lemma~\ref{lem:configuration-form} gives
$\omega_I(v_{\xi_\tau},V)=0$. No uniform bound on $\xi_\tau$ is needed.
Passing to the limit gives $\omega_I(Y-X,V)=0$.

Hence \eqref{alt:dmu} yields
\begin{equation}
 \dd\muFN(V)=\dd\murel(V)=-\omega_I(X,V)=-\omega_I(Y,V).
\end{equation}
This proves \eqref{eq:reduced} under
the identification assumed in Theorem~\ref{cor:moduli-moment-map}.
\end{proof}

\normalcolor

\end{document}